\documentclass[reprint,floatfix,twocolumn]{revtex4-2}
\usepackage[a4paper,margin=1.8cm,columnsep=0.6cm]{geometry}
\usepackage{mathptmx}
\usepackage{amsmath,amssymb,bm}
\usepackage{physics}
\usepackage{graphicx}
\usepackage[dvipsnames]{xcolor}

\usepackage{booktabs}

\usepackage[caption=false]{subfig}
\usepackage[colorlinks=true,linkcolor=blue,citecolor=blue,urlcolor=blue]{hyperref}
\usepackage{microtype}

\newcommand{\head}[1]{\textit{#1}:~}
\newcommand{\ncmd}{\newcommand}
\ncmd{\nn}{\nonumber}
\ncmd{\half}{\frac{1}{2}}
\ncmd{\mbf}[1]{\bs{#1}}
\ncmd{\gam}{\gamma}
\ncmd{\sig}{\sigma}
\ncmd{\pha}{\alpha}
\ncmd{\lam}{\lambda}
\ncmd{\dl}{\delta}
\ncmd{\kap}{\kappa}
\ncmd{\eps}{\epsilon}
\ncmd{\Lam}{\Lambda}
\ncmd{\Gam}{\Gamma}
\ncmd{\Dl}{\Delta}
\ncmd{\Ups}{\Upsilon}
\ncmd{\Om}{\Omega}
\ncmd{\om}{\omega}
\ncmd{\veps}{\varepsilon}
\ncmd{\vphi}{\varphi}
\ncmd{\vtheta}{\vartheta}
\ncmd{\tw}{\text{w}}
\ncmd{\pll}{\parallel}
\ncmd{\mc}{\mathcal}
\ncmd{\mf}{\mathfrak}
\ncmd{\bs}{\boldsymbol} 
\ncmd{\trans}[1]{{#1}^\intercal}
\ncmd{\eq}[1]{Eq. \eqref{#1}}
\ncmd{\fig}[1]{Fig. \ref{#1}}

\ncmd{\mrm}[1]{\mathrm{#1}}

\ncmd{\suppl}{\note{`Supplementary Information'}}
\ncmd{\bc}{\text{BC}}
\ncmd{\pd}[1]{\partial_{#1}}

\begin{document}

\title{
Supervised extrapolation of quantum many-body eigenstates with neural networks
}
\author{Shouvik Sur}
\affiliation{Independent Researcher}
\author{Sayan Mitra}
\affiliation{Department of Physics and Astronomy, Iowa State University, Ames, Iowa 50011, USA}
\affiliation{Ames National Laboratory, U.S. Department of Energy, Ames, Iowa 50011, USA}
\author{Chandan Setty}
\affiliation{Department of Physics and Astronomy, Iowa State University, Ames, Iowa 50011, USA}
\affiliation{Ames National Laboratory, U.S. Department of Energy, Ames, Iowa 50011, USA}
\date{\today}

\begin{abstract}
Amongst quantum manybody methods exact diagonalization enjoys the unique advantage of producing the exact  eigenstates of  many-body Hamiltonians when not limited by the exponential growth of the many-body Hilbert space. 
Here, we investigate the extent to which  neural quantum states, trained on exact diagonalization data at computationally  affordable sizes of strongly correlated electronic systems, can generalize to larger system sizes that lie beyond the capacity of present-day computing hardware. 
We develop a class of convolutional neural network quantum states (NQSs) that map each configuration of an interacting fermion system to its signed amplitude in the many-body wavefunction. 
As a concrete implementation, we apply this method to the one dimensional $t-t'-U$ Hubbard model, and demonstrate the NQS's capacity for approximating the manybody ground-state wavefunction at larger system sizes to within a few percentage infidelity and energy/site errors.
As a method for extrapolating the manybody wavefunction itself, we show that the trained NQS can reliably reproduce observables that were not part of its training, and discuss its relevance to learning the excited states of the Hamiltonian.
\end{abstract}

\maketitle

\section{Introduction} 
Exact diagonalization (ED) solves an interacting lattice model completely, but it is usually restricted to small system sizes. 
The reason behind this limitation is the exponential growth of the Hilbert space. 
For example, for the half-filled Hubbard chain the number of configurations grows almost fourfold per added sites, and at length $L=14$ sites it already exceeds $10^7$. 
In order to make progress in spite this exponential growth one may resort to approximation techniques, such as quantum Monte Carlo (MC)~\cite{foulkes2001quantum,assaad2008world,sandvik2010computational} and tensor network methods~\cite{Schollwock2011, cirac2021matrix}, or adopt carefully crafted extrapolation techniques via finite-size scaling (FSS).
Although stochastic and tensor network methods are some of the most advanced computational techniques that facilitate  the exploration of large system sizes, their  success rate greatly depends on the proximity of a quantum many-body system to certain favorable conditions, such (quasi-) one dimensionality for the density matrix renormalization group (DMRG) or sign-problem free condition for quantum MC, which limits the generic applicability of these methods, unlike exact diagonalization. 
On the other hand, FSS requires knowledge of 
an observable at several small $L$ and these results can be extrapolated only one observable at a time. 
DMRG calculations \cite{White1992,Schollwock2011} reach much longer chains, but each chain and each parameter value requires its own calculation.

Neural quantum states (NQS) offer a different route \cite{CarleoTroyer2017}. 
A neural network $\psi_\theta(\bm n)$ returns the amplitude of the many-body state on each configuration $\bm n$, and it can be fitted either variationally \cite{CarleoTroyer2017,Nomura2017} or, by   supervised learning, to known wavefunctions \cite{CaiLiu2018}. 
When the network is a convolution along the chain, the number of its weights does not depend on $L$ \cite{Choo2019}. 
The same weights then define a state on a chain of any length, and the question arises whether a network fitted on short chains already describes long ones.
Transfer of trained weights to larger systems has been used to initialize variational optimization \cite{Zen2020}. 
In spin systems the transferred state's accurate across a range of Hamiltonian parameters has been investigated~\cite{kochkov2018variational,kochkov2021learning, zhang2023dive, westerhout2020generalization}.

The development of NQS-based methods has been particularly extensive in quantum spin systems, including applications to frustrated quantum magnets \cite{kochkov2018variational,kochkov2021learning, zhang2023dive, westerhout2020generalization,Choo2019, rende2025foundation}. 
The utility of transferring information encoded in an NQS trained at small system sizes to larger systems has also been explored in the context of quantum spin models, primarily as a means of accelerating variational optimization at larger sizes \cite{Zen2020,Roth2020}. 
In comparison to spin systems, the application of NQS-based methods to interacting electronic systems, such as the Hubbard model, has been relatively less explored~\cite{zaklama2026, wu2026compact,ibarra2025autoregressive,gu2026solving}, owing in part to the additional complexity associated with learning fermionic sign structures \cite{Luo2019,Moreno2022}. 
This motivates us to investigate whether the wavefunction information accessible through ED at small system sizes can be utilized to construct NQSs for interacting electronic systems at larger sizes.

Here, we generalize the underlying principle of finite-size scaling from individual observables to the entire many-body wavefunction.
We demonstrate this approach using a minimal neural network architecture applied to the $t$-$t'$-$U$ Hubbard chain. 
We train a one-layer convolutional NQS on ED ground states of the open chain at $L=6$, $8$ and $10$, at a fixed $t'/t$, but  many values of $U$, with $U$ given to the network as an input. 
The network is exactly invariant under space inversion and time-reversal symmetries, and return real-valued probability amplitudes of either sign.
Although the local features of the network depends on $L$, its weights are $L$-independent.  
We  evaluate the same weights, without retraining, at $L=12$ and $14$ against ED, and at $L=16$, $20$ and $24$ against DMRG, at seven values of $U$ that were never used in training. 
Since the network respects the above  microscopic symmetries exactly at every $L$, it cannot acquire symmetry-breaking errors when it is evaluated beyond the training sizes. 
From a single transferred wavefunction, we obtain  spin correlations, which did not explicitly enter the training loss.
We further demonstrate that the network learns the physically consequential sign structure of the frustrated ground state, even when fidelity alone is largely insensitive to it.

\begin{figure}[!t]
\centering
\subfloat[]{
\includegraphics[width=\columnwidth]{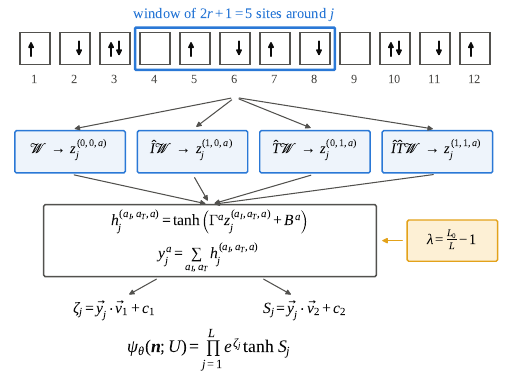}\label{fig:net:a}}
\hfill 
\subfloat[]{
\includegraphics[width=\columnwidth]{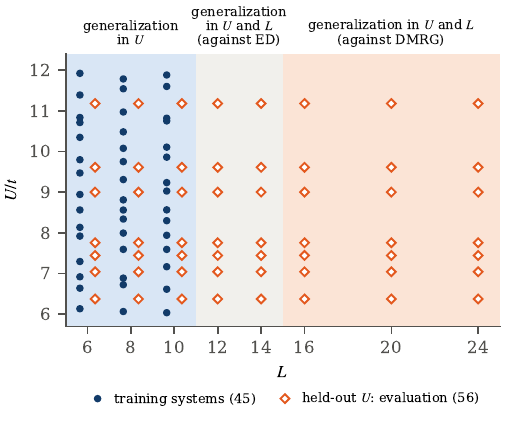}\label{fig:net:b}}
\caption{Size transfer with the symmetric convolutional NQS. 
(a) The window of $(2r+1)=5$ sites around site $j$ of configuration $\ket{\bm n}$ is read by the kernel $\mc W$ and its three symmetry-tied copies (cf. Sec.~\ref{sec:symm}); their responses are rescaled by $\vec \Gamma(\lambda)$, shifted by $\vec B(\lambda)$, passed through $\tanh$ and summed into the feature $y_j$, which gives the magnitude  and the sign term  of the probability amplitude of $\ket{\bm n}$ in the manybody wavefunction. 
(b) The training systems and the evaluation points in the $(L,U/t)$ plane. 
The discs (diamonds) mark  the $45$ training systems with $15$ values of $U$ drawn at random at each of $L=6$, $8$, $10$ (the seven held-out values of $U$, at which the network is evaluated at every $L$). 
The shading marks three regimes: generalization in $U$ ($L\le10$), generalization in $U$ and $L$ against ED ($L=12$, $14$; used for selecting the optimal network architecture; also serves as test cases for the finalized trained network), and generalization in $U$ and $L$ against DMRG ($L\ge16$, the purely test sizes).}
\label{fig:net}
\end{figure}

\section{Model and network}
We anchor our methodological developments around the open $t$-$t'$-$U$ Hubbard chain of even length $L$ for concreteness,
\begin{align}
H=-\sum_{j,\sigma}\qty[t\,c^\dagger_{j+1,\sigma}c_{j,\sigma}+t'\,c^\dagger_{j+2,\sigma}c_{j,\sigma}+{\rm h.c.} ] +U\sum_j n_{j\uparrow}n_{j\downarrow}.
\label{eq:H}
\end{align}
We will be focusing on the system at half filling, i.e. $N_\uparrow=N_\downarrow=L/2$, with $t'/t=0.7$ and $\widetilde U\in[6,12]$. 
We employ $t$ as the overall energy scale and define dimensionless ratios $\tilde O = O/t$ for any quantity $O$ with the dimension of energy. 
At large $U$, Eq.~\eqref{eq:H} reduces to a spin-1/2 chain with nearest-neighbor and next-nearest neighhbor antiferromagnetic exchange, $J_1=4t^2/U$ and $J_2=4t'^2/U$. 
Since $J_2/J_1=(t'/t)^2=0.49$ exceeds the critical value $0.2411$ \cite{Eggert1996} and it is close to the Majumdar-Ghosh point at $J_2/J_1 = 0.5$~\cite{MajumdarGhosh1969a,MajumdarGhosh1969b,DaulNoack2000}, the system can be interpreted as a molten dimer with gapped spin and charge excitations~\cite{DaulNoack2000}. 
On the open chain the dimer pattern is pinned by the ends, such that the nearest-neighbor spin correlations alternate between strong and weak bonds, and the low energy spectrum is non-degenerate.

The spectral gap in both the spin and charge sectors ensure the correlations are short-ranged.
As a consequence, it should be possible to represent the ground state with local information on the order of the correlation lengths, with the system size playing a sub-dominant role. 
Since convolutional neural networks (CNN) naturally utilize translational symmetry in the data to learn local features, we use an CNN to build an NQS representation of the ground state of $H$.
Our goal is to obtain an NQS that can extrapolate over both Hamiltonian parameters and the system size. 
To that end, we train the CNN on exact diagonalization (ED) data across a range of values of $U$ and system size $L$ at a fixed ratio  $t'/t$, and investigate how well the resultant NQS approximates the ground state at unseen $U$ and $L$, especially, larger values of $L$. 

\subsection{The network}
In the occupation number basis, $\ket{\bm n}= \ket{n_1,\dots,n_L}$ with $n_j\in \qty{0,\uparrow,\downarrow,\uparrow\!\downarrow}$, an ED ground state can be expressed as $\ket{\Psi_{\mrm{ED}}} = \sum_{\bs n}' A_{\bs{n}} \ket{\bs n}$, where the prime indicates a restricted sum over configurations that satisfy $N_\uparrow = N_\downarrow = L/2$ and the real probability amplitudes $A_{\bs{n}}$~\footnote{Since the Hamiltonian matrix is a real symmetric matrix in the number basis, all amplitudes can  be chosen to be real.}. 
The CNN we design learns the map $\ket{\bm n} \mapsto A_{\bm{n}}$. 
In order to convert $\ket{\bm n}$ into the network's input, we introduce $N_h$ hidden neurons per site. 
The input at each site is represented by a six-component vector $X_j$ (i.e. six input channels), whose first four components one-hot encodes the four possible values of $n_j$; anticipating the near-dimerization, the fifth component is the sub-lattice index $s_j = (-1)^{j+1}$; the final component represents the  interaction strength $u = (\tilde U - \tilde U_0)/\Delta \tilde U$, where $\tilde U_0$ ($\Delta \tilde U$) is the mid-point (spread) of the set of $\tilde U$ used in the training.
We note that the last two input channels do not carry information about the configuration, but informs the CNN  where it is operating on the physical lattice and the Hamiltonian it describes~\footnote{If one were to unpin $t'/t$ and use  it as a second model-parameter, then the input would have a seventh channel that would describe the Hamiltonian, along with $u$.}. 
Owing to the geometry of the physical lattice, henceforth we will focus on building an 1D CNN, and note that our methods can be straightforwardly generalized to higher dimensional lattices.

A neuron forms a weighted sum of its inputs, the \emph{pre-activation}, and passes it through a nonlinear activation function. 
In a one-dimensional convolutional layer the neurons are arranged on a lattice~\cite{zhang2023dive}. 
A neuron is labeled by its position index $j$ and a flavor index $\alpha=1,\dots, N_h$, and it reads only the $2r+1$ sites centered on $j$ such that the pre-activation,  
\begin{equation}
z_j^{\alpha} = \sum_{\delta=-r}^{r} \sum_{c=1}^{6} \mc W_{\delta}^{\alpha c} X_{j+\delta}^{c},
\label{eq:z}
\end{equation}
where the tensor $\mc W$ is the kernel (or filter) of the CNN, $\delta$ is the offset from the center of the window. 
We note that the  kernel depends on $\delta$ but not on $i$, which implies that every position uses the same weights~\cite{zhang2023dive}.
Consequently, the number of weights, $N_W = N_h\times 6\times (2r + 1)$, does not depend on $L$.
The same network can therefore be evaluated on any chain length, which is the precondition for size transfer.
In order for the pre-activation to remain well-defined near and at the edges of the finite lattice, we pad the input by $r$ values of zeros on both ends by introducing $X_{1-i} = X_{L+i} =  0$ where $i=1, 2, \ldots, r$.

While the physics in the bulk of the chain is minimally affected by finite-size effects, the behavior in the vicinity of the edges is more strongly affected by the finiteness of the chain. 
In order to account for this, we pass the pre-activation of each neuron through a $\tanh$ activation function, with explicitly size-sensitive coefficients (for prior work introducing and applying similar strategies see~\cite{ioffe2015batch,dumoulin2017learned,perez2018film,tonner2026parametric,fu2026foundation}),
\begin{align}
h_j^\alpha = \tanh\qty(\Gamma^\alpha z_j^\alpha + B^\alpha) 
\end{align}
where $\Gamma^\alpha = 1 + \lambda \gamma^\alpha $ and $B^\alpha = b_1^\alpha + \lambda b_2^\alpha$ with $\lambda = L_0/L - 1$ ($L_0$ is the mid-point of the system sizes present in the training data)~\footnote{We note that \emph{a priori} there are two ways the network could be explicitly informed about the system size for each  training data, beyond the implicit knowledge that results from the padding.
The first, albeit less obvious option, is the one described above.
The second and more straightforward  option was to include it as part of the input $\bm X$ by extending the size of $X_j$ from six to seven, which would place the information about $L$ on the same footing as $U$.
But this strategy was found to lead to inferior performance of the network. Moreover, $L$ enters the results as an infra-red cutoff, analogous to temperature, and physically should not be treated on par with the Hamiltonian parameters.}.
This definition of $\vec{\bm h}$ (we use $\vec{O}$ and $\bm O$ to represent vectors over the internal index and site index, respectively) decouples the system-size information from the trainable parameters of the CNN which facilitates the transfer of the trained network across system sizes.

For the CNN to learn the probability amplitude associated with each allowed $\ket{\bm n}$ in the ground state wavefunction, we approximate $A_{\bm{n}}$, up to a normalization, by 
\begin{align}
\psi_\theta(\bm n;U) = \prod_{j=1}^L e^{\zeta_j} \tanh S_j,
\label{eq:net}
\end{align}
with $\zeta_j = \vec h_j \cdot \vec v_1 + c_1$ and $S_j= \vec h_j \cdot \vec v_2 + c_2$, which has the form of a correlator product state (CPS)~\cite{Changlani2009}.
The subscript $\theta = \{\mc W, \vec \gamma, \vec b_1, \vec b_2, \vec v_1, \vec v_2, c_1, c_2 \}$  collects all trainable parameters of the network. 
The exponential term is positive and learns part of the magnitude of the amplitude; the second term's primary role is to  learn the sign, although it also contributes to the magnitude.
Here, we have chosen a local strategy (i.e. $j$-dependent) for learning both features of $\psi_\theta$ because it was found to lead to better generalization at unseen $U$ and $L$ than a global strategy.

\subsection{Implication of the symmetries of H} \label{sec:symm}
In the most general network with the architecture above, the total number of trainable weights would be $N_{\rm{params}} = N_W + 5\times N_h + 2 $. 
The Hamiltonian, however, is invariant under space inversion, time reversal, and $SU(2)$ spin-rotational symmetries.
The presence of these symmetries implies that all $N_{\rm{params}}$ parameters are not independent.
In order to minimize the total number of redundant parameters we constrain the NQS  wavefunction $\ket{\Psi_\theta} = \sum_{\bs n}' \psi_\theta(\bs{n}; U) \ket{\bs n}$ by the space-inversion ($\hat I$)  and time-reversal ($\hat T$) symmetries. 
We note that since the wavefunction is real, the time-reversal symmetry manifests as a $\mathbb Z_2$ spin-flip symmetry in the position space. 

\begin{align}
\hat I \ket{\Psi_\theta} = \sum_{\bs n}{}^{'}  \psi_\theta(\bs{n}; U) ~ \hat I \ket{\bs n} = \sum_{\bs n}{}^{'}  \psi_\theta(\hat I \bs{n}; U) ~ \ket{\bs n}.
\end{align}
Because  $\ket{\Psi_\theta}$ is approximating a non-degenerate eigenstate of $H$, it should be invariant under $\hat I$, $\hat I \ket{\Psi_\theta} = \ket{\Psi_\theta}$, which implies
\begin{align}
\psi_\theta(\hat I \bs{n}; U) = \psi_\theta(\bs{n}; U).
\label{eq:I-constraint}
\end{align}
There are three ways of satisfying Eq.~\eqref{eq:I-constraint}, viz. (i) learn from data, which is approximate and inefficient; (ii) symmetrize the network's output as $\psi_\theta(\bs{n}; U) \mapsto [\psi_\theta(\hat I \bs{n}; U) + \psi_\theta(\bs{n}; U)]/2$, incurs additional computational costs; (iii) introduce constraints such that $\hat I$ only reshuffles the neurons.
We adopt path (iii) because it reduces computational costs by reducing the number of network parameters. 
Since the only dependence of $\psi_\theta$ on the neurons is through $\vec{\bm z}$, constraint in (iii) manifest as transformation rules for the kernel-tensor $\mc W$ under symmetry operations.

Since $\hat I n_j = n_{L - j + 1}$, under $\hat I$ the input vector transforms as 
$X_j^c(\hat I \bs n) = \sigma_c X_{L+1 -j}^c(\bs n)$.
Here, $\sigma_c$ is the character of space-inversion in the one-dimensional irreducible representation carried by channel $c$, and equals $\pm 1$ because $\hat I$ is an involution.
We find that $\sigma_c = 1$ for the one-hot encoding channels and $u$, and $\sigma_c = -1$ for the sublattice index channel since $s_{L+1-j} = - s_j$ for an even $L$.
Applying the transformation rule for $\vec{\bm X}$ to the pre-activation we obtain
\begin{align}
z_j^\alpha(\hat I \bs n) = \sum_{\delta, c} \sigma_c \mc W^{\alpha c}_{-\delta} X_{\bar j + \delta}^c,
\end{align}
where $\bar j = (L + 1 - j)$, the space-inversion partner of $j$.
By the requirement in (iii),  $z_j^\alpha(\hat I \bs n)$ must equal the pre-activation of a neuron at site $\bar j$. 
Therefore, 
\begin{align}
\mc W^{\rho_I(\alpha) c}_\delta = \sigma_c \mc W^{\alpha c}_{-\delta} 
~ \Rightarrow ~ 
\mc W^{\alpha c}_{\delta} \overset{\hat I}{\to} \sigma_c \mc W^{\rho_I(\alpha) c}_{-\delta}.
\end{align}
Since $\rho_I^2(\alpha) = \alpha$, it follows that $\rho_I$ acts as a permutation in the flavor space.
After recognizing $X_j^c(\hat T \bs n) = X_{j}^{\tau(c)}(\bs n)$ with $\tau(c)$ flipping the spin at site $j$, similar considerations for $\hat T$ leads to the constraint 
\begin{align}
\mc W^{\alpha c}_{\delta} \overset{\hat T}{\to} \mc W^{\rho_T(\alpha) c}_\delta.
\end{align}
We note that in deriving the transformation rules under both $\hat I$ and $\hat T$, the simplifying effect of the half-filling condition on the sign of the wavefunction has been utilized.

Collecting the results together, we observe that each of $\rho_I$ and $\rho_T$ splits the flavors into pairs, and the position of a flavor within a pair is a binary label. 
Since the actions of $\hat I$ and $\hat T$ on the kernel commute, the two binary labels are independent, which implies we can decompose the flavor index $\alpha$ as $(a_I, a_T, a)$ where $a_I, a_T \in \qty{0, 1}$ and $a = 1, 2, \ldots, f_0$ with $f_0 = N_h/4$.
This decomposition simplifies the action of $\rho_\kappa$ with $\kappa = I, ~T$ in the flavor space, $\rho_I(\alpha) = (1 - a_I, a_T, a)$ and $\rho_T(\alpha) = (a_I, 1 -  a_T, a)$, and relates the $(a_I = 0, a_T=0)$ ``block'' to the $a_\kappa \neq 0$ blocks,
\begin{align}
\mathcal W_\delta^{(a_I, a_T, a) \, c} =  \qty(\sigma_c)^{a_I} \mathcal W_{(-1)^{a_I} \, \delta}^{(0, 0, a) \, \qty(\tau(c))^{a_T}}.
\end{align}
Therefore, the network needs to only learn $\mc W^{(0, 0, a)\, c}_\delta$.

The effects on the other network parameters are as follows. 
The pre-activations are reshuffled as,
\begin{subequations}
\begin{align}
& z^{(a_I, a_T,a)}_j(\hat I \bm n)=z^{(1-a_I, a_T, a)}_{L+1-j}(\bm n), \\
& z^{(a_I, a_T,a)}_j(\hat T \bm n)=z^{(a_I,1-a_T,a)}_{j}(\bm n).
\end{align}
\end{subequations}
For this reshuffling to leave $\psi_\theta$ unchanged, $\gamma^\alpha, b_1^\alpha, b_2^\alpha, v_1^\alpha, v_2^\alpha$ must depend on $a$ only.
The readouts then take the form $\zeta_j = \sum_{a=1}^{f_0} v_1^a\,y^a_j + c_1$ and $S_j = \sum_{a=1}^{f_0} v_2^a\,y^a_j + c_2$ with the neuron output 
\begin{align}
y^a_j=\sum_{a_I, a_T = 0, 1} h^{(a_I, a_T,a)}_j    
\end{align} 
being a sum over each symmetry group orbit with equal weights.
We note that since $\hat I$ maps $y_j^a \to y_{L+1-j}^a$ and $\hat T$ leaves $y_j^a$ unchanged, $\psi_\theta$, being  a product over sites, is left invariant under the action of either symmetry operations.
Thus, the number of free parameters is reduced from $N_{\rm params} = 30N_h+5N_h+2$ to $30 f_0 + 5 f_0 + 2$:  for $f_0=16$  this is $562$ instead of the general network's naive parameter count $2242$.
In Fig.~\ref{fig:net:a} we summarize the architecture of the symmetry-constrained  CNN.

\section{Training and evaluation} \label{sec:train}
We fix $(f_0, r) = (16, 2)$ and train the network on exact ground states at $L=6$, $8$ and $10$, with $15$ values of $\widetilde U$ drawn at random in the interval $[6,12]$ at each size. 
The loss of one system is
\begin{align}
\mathcal L&=-\frac{\ln F}{L}+\kappa\,\frac{E-E_0}{L},\nonumber\\
F&=\frac{|\langle\Psi_\theta|\Psi_{\rm ED}\rangle|^2}{\langle\Psi_\theta|\Psi_\theta\rangle\langle\Psi_{\rm ED}|\Psi_{\rm ED}\rangle},
\label{eq:F}
\end{align}
where $F$ is the fidelity with the ED ground state, $\kappa=0.1/t$~\footnote{This value of  $\kappa$ was determined by a Pareto-front-like optimization of $\mc{L}$ to produce the highest possible  fidelity of the NQS, $\Psi_\theta$, while minimizing the error in energy/site.}, $E$ is the energy of the NQS, $\Psi_\theta = \sum_{\bm n}' \psi_\theta(\bm n; U) \ket{\bm n}$, and $E_0$, $\Psi_{\rm ED}$ are the ED  ground-state energy and wavefunction. 
The fidelity term penalizes every wrong amplitude; the energy term additionally penalizes those errors in the learned amplitudes that cost energy, and in particular wrong signs. 
Each network is trained from ten random initializations (seeds); eight of them were evaluated at all test sizes, and all numbers below refer to these eight. 
We test at $\widetilde U=9$ and at six held-out values, $\widetilde U=6.37$, $7.04$, $7.44$, $7.76$, $9.61$ and $11.18$; none of the seven was used in training. 
The data organization scheme is portrayed in Fig.~\ref{fig:net:b}.

The network returns the amplitude of one configuration $\bm n$ at a time. 
An expectation value therefore requires amplitudes of many configurations,
\begin{align}
& \langle O\rangle =\sum_{\bm n}p(\bm n) O_{\rm loc}(\bm n),
\label{eq:O}
\end{align}
where the probability distribution over configurations 
\begin{align}
p(\bm n) =  \frac{|\psi_\theta(\bm n)|^2}{\sum_{\bm n}|\psi_\theta(\bm n)|^2} 
\label{eq:p}
\end{align}
the value of $O$ seen from configuration $\bm n$ (i.e. local in the configuration space)  
\begin{align}
O_{\rm loc}(\bm n) =\sum_{\bm n'}O_{\bm n\bm n'}\frac{\psi_\theta(\bm n')}{\psi_\theta(\bm n)}.
\end{align}
For diagonal operators, such as $S^z_iS^z_j$, it is simply the value of $O$ on $\bm n$; for the energy it involves the amplitudes, including their signs, of all configurations connected to $\bm n$ by one hop. 
We note that expressing $\expval{O}$ in the form of Eq.~\eqref{eq:O} allows its  determination by sampling over configurations for large system sizes.
For $L\le14$ we evaluate Eq.~\eqref{eq:O} exactly, by enumerating all $1.2\times10^7$ configurations at $L=14$.
At $L=24$ there are $7.3\times10^{12}$ configurations, and we instead sample them with probability $p(\bm n)$ by Metropolis Monte Carlo (MC) \cite{BeccaSorella2017}, with $256$ independent Markov chains per point~\footnote{The statistical error of a mean is obtained from the spread of the Markov-chain means, and we quote the largest of the eight per-seed errors at each $(L,U)$, because the local energy has heavy tails. 
By the split-$\hat R$ criterion \cite{GelmanRubin1992,Vehtari2021}, $496$ of the $504$ convergence values satisfy $\hat R<1.05$, and the largest is $1.078$. 
The references are ED for $L\le14$ and DMRG (TeNPy \cite{TeNPy}, bond dimension $512$, truncation error $\le6.4\times10^{-11}$) for $L\ge16$.}.

\section{Size transfer: Generalizing finite-size scaling}
Numerical simulations of manybody systems  often rely on finite-size scaling (FSS), which extrapolates one quantity at a time, such as the ground-state energy. 
By contrast, a neural network that transfers the full manybody wavefunction to larger system sizes simultaneously provides access to all observables that can be computed from a wavefunction. 
These include quantities that do not exist beyond the training sizes, such as correlation functions and entanglement measures. 
Moreover, because such a network is trained on exact eigenvectors of the Hamiltonian,  it is not tied to the ground state and  excited eigenstates can be learned and transferred in the same way.
The latter can provide access to matrix elements between eigenstates at sizes beyond the reach of exact diagonalization. 

As a first application of the methodologies developed in the last section, we focus on the ground state of $H$ and ground state observables. 
In the computation reported below, we will utilize the CPS structure of $\psi_\theta$ which makes stochastic sampling unnecessary at even the largest system sizes, and help  resolve two potential sources of errors in such NQS: the training error, generally tied to the architecture of the network, and the errors due to finite size effects of the physical system (here, the 1D lattice). 
It also shows that in the ground state of the $t$-$t'$-$U$ Hubbard chain, configurations with a negative amplitude occur with a total probability that is less that $0.5\%$, yet they control up to $7\%$ of the ground state energy. 
The sign learned by the network recovers most of this energy for $\tilde U \gtrsim 7.4$.

\subsection{Fidelity and groundstate energy}
\begin{figure}[!t]
\centering
\subfloat[]{
\includegraphics[width=0.95\columnwidth]{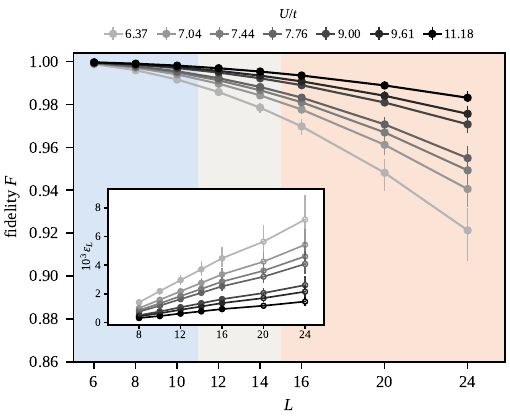}
} 
\hfill
\subfloat[]{
\includegraphics[width=0.95\columnwidth]{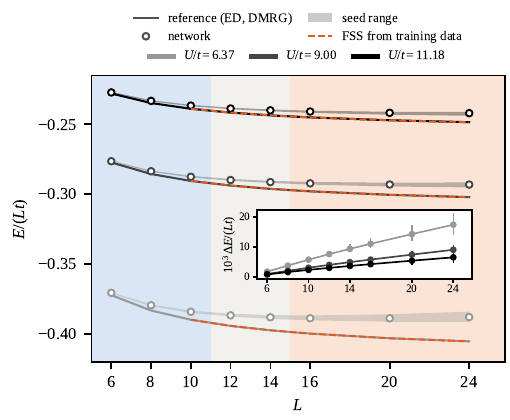}
}
\caption{Fidelity and ground state energy  of the transferred state. 
(a) Fidelity $F$ with the exact ground state at the seven held-out $U$; bars indicate seed-spread. Inset: size increment $\varepsilon_L$  per size increment  $\Delta L = 2$ ($\Delta L = 4$) for $L\leq 16$ ($L> 16$).
(b) Energy per site of the network (circles: mean over the eight seeds; gray band: range over seeds/seed-spread) and of the reference (lines: ED for $L\le14$, DMRG for $L\ge16$) at three held-out values of $U$. 
Dashed curves are plots of the extrapolations  of the training energies by finite-size scaling, extrapolated from $L=6$, $8$, $10$. Inset: energy error per site; bars: seed-spread.  
Shading as in Fig.~\ref{fig:net}(b).}
\label{fig:energy}
\end{figure}

Since the fidelity and the energy error per site, $\Delta E/L=(E-E_0)/L$,  directly inform the loss function, $\mc L$, we begin our analysis of the network's performance in learning and extrapolating the ground state in terms of these two quantities, as  summarized in Fig.~\ref{fig:energy}.
At $L=14$, where all configurations of the Hubbard chain are new for the network, the fidelity with the exact (ED) ground state lies in the range  $F=0.979$--$0.995$ and $\Delta\tilde E/L=0.0036$--$0.0093$, i.e. $1.5$-$2.3\%$ of the energy. 
At $L=24$, more than twice the largest training size, the fidelity with the DMRG ground state is $F=0.92$-$0.98$ and $\Delta\widetilde E/L={0.0065}$-${0.0174}$, or {$2.6$}-$4.3\%$ of the DMRG energy. 
The error is largest at the smallest $U$, which tracks the increase in charge and spin fluctuations.

In order to quantify the loss of fidelity per pair of newly added sites we introduce the quantity $\varepsilon_L= - \tfrac12 \ln F(L)/F(L-\Delta L)$ with $\Delta L = 2$ ($\Delta L = 4$) for $L\leq 16$ ($L> 16$), and plot it in the inset of Fig.~\ref{fig:energy}(a).
It exhibits a linear scaling with $L$, albeit with a very weak slope ($\sim 10^{-4}$). 
A potential cause is the bulk-edge mixing in the small-$L$ training sets ($L = 6, 8$) which trains the network in a way that leads to the deviation of $\varepsilon_L$ from the anticipated scaling form, which is  expected to be independent of $L$. 

Figure~\ref{fig:energy}(b) shows the energy per site of the transferred state, and its inset ${\Delta \tilde E}/L$. 
We observe a steady deviation of the energy/site obtained from the NQS in comparison to the ED and DMRG energies/site.
It is quantified in the inset by ${\Delta \tilde E}/L$ which grows linearly but slowly with $L$ with the growth slowing with increasing $\tilde U$. 
Specifically, at $\widetilde U=9$ it increases by $0.9\times10^{-3}t$ per two added sites between the exact sizes $L=12$ and $14$, and on average by $0.8\times10^{-3}t$ per two sites between $L=16$ and $24$ ({$3.3\times10^{-3}t$ over eight sites, with a standard deviation of $0.7\times10^{-3}t$ over the seeds}). 
As mentioned earlier, such errors may arise either from the network architecture or from the more conventional finite-size effect or a combination of the two. 
In the next two subsections, we examine each source; first, the role of the form of $\psi_\theta$, and next by comparing with conventional finite-size scaling.

\subsection{Sign structure}
\begin{figure}[!t]
\centering
\includegraphics[width=\columnwidth]{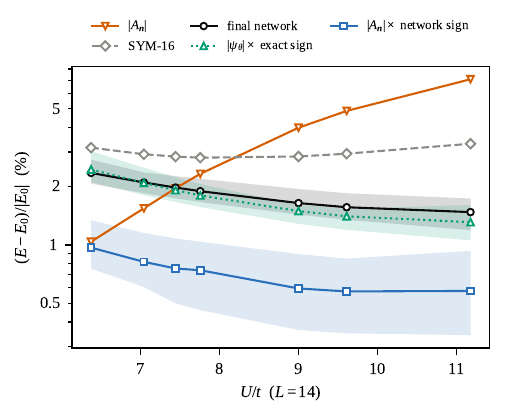}
\label{fig:sign:U}
\caption{Importance of learning the sign of probability amplitudes. 
The trained network (``final network'') can learn both the signs and the magnitudes of the probability amplitudes of $\ket{\bm n}$ in the wavefunction. 
Its energy/site error is contrasted with other variants of the network and the actual wavefunction to demonstrate the relative importance of accurately learning the signs vs. magnitudes of the amplitudes.
We exemplify with the $L=14$ data at various $\tilde U$'s obtained by ED and the network's evaluation.
Here, ``$|A_{\bm n}|$'' (``$|\psi_\theta|$'')  is the ED ground state (trained network's representation of the wavefunction) with the sign of the amplitude suppressed; ``network sign'' (``exact sign'') refers to the signs learned by the network (in the ED wavefunction); ``SYM-16'' refers to a variant of the present network, independently trained on the same training data, but architecturally incapable of learning the sign of the amplitudes.
The shaded regions around the data represents seed-spread where applicable.
}
\label{fig:sign}
\end{figure}

In the basis used here the configurations with negative amplitudes carry  approximately $0.04$-$0.5\%$ of the total probability at $L=6$-$14$. 
The fidelity hardly sees the sign due to such small weights, which is underscored by the fact that 
even the state with the exact magnitudes and no sign at all (i.e. replacing $A_{\bm n} \to |A_{\bm n}|$) has $F \geq 0.98$. 
The energy, by contrast, is sensitive to the sign. Removing it changes the energy by
\begin{equation}
E(|A_{\bm n}|)-E_0=2 \sideset{}{'} \sum_{\bm n\neq\bm n',\;A_{\bm n} A_{\bm n'}<0}  H_{\bm n\bm n'}\,|A_{\bm n}|\,|A_{\bm n'}|.
\label{eq:signcost}
\end{equation}
Thus, each term pairs a small negative amplitude with a large positive amplitude of a neighboring configuration, such that  the energy cost is of first order in the negative amplitudes, while the loss of fidelity is of second order. 
In particular, the ED ground state with $A_{\bm n} \mapsto |A_{\bm n}|$ has a relative energy error of $0.6$--$7.1\%$, which exceeds the error of the network at $28$ of the $35$ points on the $(L,U)$ plain with $L\le 14$ and grows with $U$.
In Fig.~\ref{fig:sign} we demonstrate this trend as a function of $\tilde U$   at a fixed $L=14$ (the largest system size handled by ED in this work). 
Therefore, it is clear that the network needs to learn the signs of the probability amplitudes in order to improve the accuracy of the energy/site.
This very requirement is addressed by our choice of \mbox{$\psi_\theta$} in Eq.~\ref{eq:net}. 
For reference, in Fig.~\ref{fig:sign}, we also show the behavior of the relative error in a variant of the network, labeled ``SYM-16'', where $\psi_\theta$ is not configured to learn the sign of $A_{\bm n}$, i.e. in the absence of the $\tanh{S_j}$ factor.

For completeness, in Fig.~\ref{fig:sign}, we additionally compare the relative energy error incurred by the network if either the magnitudes or the signs of the probability  amplitudes are replaced by their exact values.
We deduce that dropping the sign altogether costs more energy than the errors in the learned magnitudes for $\tilde U \gtrsim 7.4$ (cf. the ``SYM-16'' NQS  and the ED wavefunction with $|A_{\bm n}|$). 
While the network we trained (``final network'' in the figure) learns both the signs and the magnitudes of the amplitudes, the errors in the learned signs cost little, as long as it is learning the signs.
The latter observation also implies that our network learns the sign of the actual wavefunction fairly well.
Finally, since the lowest relative error is obtained for states with the magnitude of the weights pinned at the ED values and the signs matching $\psi_\theta(\bm n)$, we conclude that the energy/site errors we encounter in our network [cf. Fig.~\ref{fig:energy}(b)] mostly originate from the errors in learning the magnitude.

\subsection{Comparison with finite-size scaling}
For individual observables, such as the energy/site, the training data offers a simpler route at extrapolating to larger system sizes: finite size scaling (FSS). 
Since the system is gapped, we expect the energy $E(L)=L E_\infty + 2 E_s$ up to exponentially small terms in $L$, where $E_\infty$ is the bulk energy/site and $E_s$ is the contribution from each end of the open chain. 
We first interpolate the training energies at each of $L=6$, $8$, $10$ in $U$ to the held-out values of $U$ (see Fig.~\ref{fig:net:b}), then by fitting this interpolated form to $E/L=e_\infty+a/L+b/L^2$ through the three sizes, we extrapolate.
The result agrees with the exact energies to a relative error of at most $4.6\times10^{-5}$ at $L=14$ and $1.1\times10^{-4}$ at $L=24$ [dashed lines in Fig.~\ref{fig:energy}(b)], two orders of magnitude better than the network. 
The limitation of the network is visible before any transfer in $L$: on its own $45$ training systems the relative energy error is non-zero, which is in contrast to the ``training'' or fitting data that the FSS uses which are exact.
Thus, the NQS is attempting to size-transfer or extrapolate-in-$L$ data that contains built-in errors, unlike the FSS, which unsurprisingly leads to an inferior performance of the former than the latter.
FSS, however, extrapolates a quantity that is  chosen in advance, and strictly from existing or relatively accurately interpolatable data sets.
By contrast, the NQS extrapolates entire wavefunctions, which provide access to all possible information contained within it.

\begin{figure}[!t]
\centering
\includegraphics[width=0.9\linewidth]{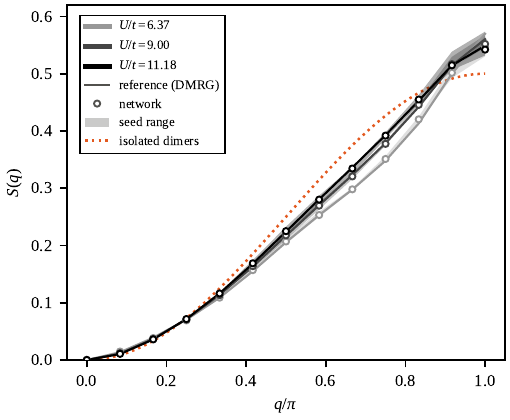}
\caption{Spin structure factor $S(q)$ of the transferred ground state at $L=24$ and three held-out values of $U/t$. Solid lines represent the DMRG results, circles the mean over eight independently trained networks, and shaded regions the range over the networks. The dotted line represents the limit of isolated spin singlets, $S_{\mathrm{dimer}}(q)=(1-\cos q)/4$. The NQS was trained on ground-state wavefunctions at $L=6,8,10$, without explicitly targeting $S(q)$.}
\label{fig:Sq}
\end{figure}

\subsection{Size transfer of the spin structure factor}
In order to demonstrate the capacity of the NQS to extrapolate observables that the network has not explicitly trained on, we investigate the equal-time spin structure factor, which characterizes the spatial organization of magnetic correlations. 
Defining the Fourier component of the spin density, $S_q^z=L^{-1/2}\sum_j e^{iqj}S_j^z$ with $S_j^z=(n_{j\uparrow}-n_{j\downarrow})/2$, we obtain
\begin{align}
S(q)&=\langle S_{-q}^zS_q^z\rangle =\frac{1}{L}\sum_{i,j}\cos[q(i-j)]\langle S_i^zS_j^z\rangle,
\label{eq:Sq-defn}
\end{align}
where we evaluate $S(q)$ at $q=2\pi m/L$, with $m=0,\ldots,L/2$. 
Since $S_i^zS_j^z$ is diagonal in the occupation-number basis, $S(q)$ depends only on the magnitudes of the amplitudes of the wavefunction. 
We utilize the finite spatial extent of $\psi_\theta$'s constituent factors (recall that it is a site-wise product) to compute the two-point functions exactly through a transfer-matrix recursion that incorporates the constraints on $N_\uparrow$ and $N_\downarrow$.
In particular, since  each factor involves only $2r+1$ consecutive sites, sums over configurations involving $|\psi_\theta|^2$ can be expressed as contractions of transfer matrices whose auxiliary indices retain the occupations of \(2r\) sites.
The constraints on $N_\uparrow$ and $N_\downarrow$ are incorporated by augmenting these indices with the cumulative particle numbers~\cite{Singh2011}. 
Thus, the two-point functions entering $S(q)$ are evaluated exactly by inserting the local spin operators into the transfer-matrix contraction~\cite{Schollwock2011}, without Monte Carlo sampling.

Since the system lies close to the Majumdar--Ghosh point in the large-$U$ limit, we  consider the structure factor of a chain of isolated spin singlets as a reference to distinguish the correlations associated with individual dimers from those arising from their coupling. 
In the $U \gg t, t'$ limit, $\langle(S_i^z)^2\rangle=1/4$, while $\langle S_i^z S_{j\neq i}^z\rangle=-1/4$  for the two spins belonging to the same singlet and vanishes otherwise. 
Consequently, Eq.~\eqref{eq:Sq-defn} reduces to
\begin{equation}
S_{\mathrm{dimer}}(q)=\frac14(1-\cos q).
\end{equation}
The deviations of $S(q)$ from this form encode the effects of correlations between dimers  and of charge fluctuations that are suppressed in the large-$U$ limit.

In Fig.~\ref{fig:Sq}, we compare the structure factor obtained from the NQS with that computed using DMRG at $L=24$. 
While the latter approximately follows $S_{\mathrm{dimer}}(q)$ at small $q$, it exhibits a depletion of weight at intermediate $q$ and an enhancement in the vicinity of the antiferromagnetic wave vector, $q=\pi$, where $S(\pi)=0.549$--$0.570$ across the seven held-out values of $U$. 
The NQS reproduces both features without having been explicitly trained on spin correlations. 
The maximum of $S(q)$ is located at $q=\pi$ for every independently trained network at all investigated values of $L$ and $U$, leading to an underestimation of $S(\pi)$ by only $1.2$--$4.0\%$ at $L=24$ in the seed-averaged results. 
Thus, the transferred wavefunction captures much of the evolution of the spin correlations beyond the system sizes on which the NQS was trained.
This suggests that the size-transfer of physical observables may remain relatively accurate even when the global accuracy of the state (encoded by the fidelity, for example)  deteriorates.

\section{Conclusion}
We have demonstrated size transfer of a neural quantum state for an interacting fermion chain. 
A sign-aware, inversion and time-reversal symmetric convolutional neural network with $562$ size-independent weights was trained on exact ground states of chains of up to $L=10$ sites. 
Without any retraining, it produces the ground state of chains of up to $L=24$ sites at unseen interaction strengths.
The size-extrapolation incurs an error expressible through energy per site and fidelity. 
At the largest extrapolated system size in this work, $L=24$, the former (latter) is in the range $2.6$-$4.3\%$ ($0.92$-$0.98$) of the ground state energy (wavefunction) obtained from DMRG simulations.
By virtue of extrapolating an entire wavefunction, our method was shown to be able to compute observables that were not explicitly included in training the network  at unseen interactions strengths and system sizes, underscoring its utility.

We note that the methodologies developed here are not limited to learning ground state wavefunctions, and can be used with appropriately modified symmetry constraints  to learn and size-transfer excited states.
Thus, our method establishes supervised learning and size extrapolation of quantum many-body eigenstates as a computational paradigm, that can use exact eigenvectors at computationally accessible system sizes to construct transferable representations of eigenstates at substantially larger sizes.
Unlike conventional finite-size scaling, our  approach extrapolates quantum states instead of predetermined observables. 
It thereby provides a route toward  learning and computing static observables, quantum information measures, excitation spectra, transition matrix elements, and ultimately many-body spectroscopy and dynamics.

~ \\

\acknowledgements 
SM and CS are supported by Iowa State University start-up funds and Laboratory Directed Research and Development program at Ames Lab 
with the U.S. Department of Energy.
~ \\ 

\head{Use of AI tools} Claude Code (Anthropic) was used for optimizing and developing parts of the codebase, running and monitoring computing jobs on Google Colab servers, and preparing figures. 
Claude (Anthropic) was used for proof-reading the completed manuscript. 
SS reviewed all AI generated content. 
The authors take full responsibility for the content of this work. 

~ \\ 

\head{Data availability} All data files are available at the Zenodo repository~\cite{zenodo}.

~ \\

\head{Note added} While preparing this manuscript, we became aware of two concurrent works that transfer NQSs to larger system sizes using distinct neural network architectures in the hole-doped two-dimensional Hubbard model~\cite{Chi2026, Loehr2026}.
Both works minimize the variational energy on smaller lattices at a fixed interaction strength. 
Here, we instead train on exact eigenvectors of small systems, and a single network extrapolates in system size without further optimization and at interaction strengths not used in training. 
No variational minimization is involved, and our approach is not restricted to ground states.

\bibliographystyle{unsrtnat}
\bibliography{refs}

\end{document}